\documentclass[final,english]{bullsrsl}

\usepackage[utf8]{inputenc}
\usepackage[T1]{fontenc}
\usepackage{natbib}          
\usepackage{graphicx}
\usepackage{doi} 

\begin{document}
\title{Correlated changes in the pulsation spectrum of and the mass loss from KIC 9715425 (B3-5e)}

\author[affil={1}, corresponding]{Alžběta}{Oplištilová}
\author[affil={2}]{Dietrich}{Baade}
\author[affil={3}]{Thomas}{Rivinius}
\author[affil={4,5}]{Jonathan}{Labadie-Bartz}
\author[affil={6}]{Qing}{Gao}

\affiliation[1]{STAR Institute, Université de Liège, B5c, Allée du 6 Août 19c, 4000 Liège, Belgium}
\affiliation[2]{European Organisation for Astronomical Research in the Southern Hemisphere (ESO), Karl-Schwarzschild-Str. 2, 85748 Garching b. München, Germany}
\affiliation[3]{European Organisation for Astronomical Research in the Southern Hemisphere (ESO), Casilla 19001, Santiago 19, Chile}
\affiliation[4]{DTU Space, Technical University of Denmark, Elektrovej 327, Kgs., Lyngby, 2800, Denmark}
\affiliation[5]{LIRA, Paris Observatory, CNRS, PSL University, Sorbonne University, Université Paris Cité, CY Cergy Paris University, 5 place Jules Janssen, 92195 Meudon, France}
\affiliation[6]{Dengjiatun Village, Yufa Town, Daxing District, Beijing, 102602, People’s Republic of China}

\correspondance{aoplistilova@uliege.be}

\maketitle

\begin{abstract}
The mechanism by which Be stars sustain their circumstellar discs through episodic mass-loss events remains an open question in stellar astrophysics.  Pulsations are a nearly ubiquitous property of Be stars and provide a natural mechanism for generating the strongly variable conditions that may trigger episodic mass loss.
We aim to test whether the superposition of multiple pulsation modes can enhance the conditions for mass loss and trigger mass-loss events.
We analysed nearly four years of Kepler observations of KIC 9715425 (B3-5e) providing an~exceptionally detailed photometric record.  The light curve captured one major outburst (amplitude $\approx 0.25$\,mag; duration $\approx 3$\,yr) preceded by a series of five minor brightenings lasting 2–3~weeks each.  ASAS-SN observations cover a second major outburst 13\,yr after the first one.  Using time-series frequency analysis, we computed pulsation spectra and detected rich spectra of frequencies during different phases of the light curve.  We investigated the temporal correlation between non-radial pulsation (NRP) phase alignment and mass-loss events.
Following the~onset of the major outburst detected by Kepler, most previously detected frequencies increased substantially in amplitude, while a multitude of new frequencies developed.  The resulting time-frequency diagram resembles a `starquake' and may indicate the excitation of numerous Rossby waves.  The~minor outbursts preceding the major outburst occur only near integer multiples of the period $P = 1/0.0304 \approx 32.9$\,d coinciding with `tremolos', short intervals of increased photometric variability caused by beating patterns. 
We interpret the correlation between mass-loss events and the multiple NRP modes being in-phase as evidence for pulsation-driven mass loss.  Given the similar behaviour of other Be stars, we suggest that this is a symptomatic description of the~Be phenomenon at large.  However, the physical mechanism that ultimately ignites the~Be-star engine (the `starquake') remains without direct observational guidance.
\end{abstract}


\section{Non-radial pulsations as a trigger of mass-loss events}

While the growth and dissipation of Be discs are well described by the viscous decretion disc (VDD) model \citep{Vieira2017MNRAS.464.3071V, Rimulo2018MNRAS.476.3555R}, the model does not address the~mass-loss process.  The mechanism that causes some B-type stars to lose material and form quasi-Keplerian gaseous discs around their equators remains unclear.  Be stars rotate at only 60\%--90\% of their critical velocity \citep{Rivinius2013A&ARv..21...69R}, with the distribution peaking at ~70\% of the critical velocity \citep{Zorec2016A&A...595A.132Z}, suggesting that rotation alone cannot lift material into orbit.  The episodic nature of mass-loss events \citep{Rivinius2001A&A...369.1058R, Baade2018pas8.conf...69B} therefore requires a variable triggering mechanism.  The fact that at least 97\% of Be stars are multi-mode pulsators \citep{Labadie-Bartz2022AJ....163..226L} suggests that pulsations may provide the necessary time-dependent conditions for mass ejection.  Consequently, a leading hypothesis is that NRPs provide the additional energy and/or angular momentum needed to trigger mass-loss events \citep{Baade2016A&A...588A..56B, Baade2018A&A...620A.145B, Baade2018pas8.conf...69B, Baade_Rivinius2020svos.conf...35B, Kurtz2015MNRAS.450.3015K}.

\begin{figure}[h]
\centering
\includegraphics[width=15.3cm]{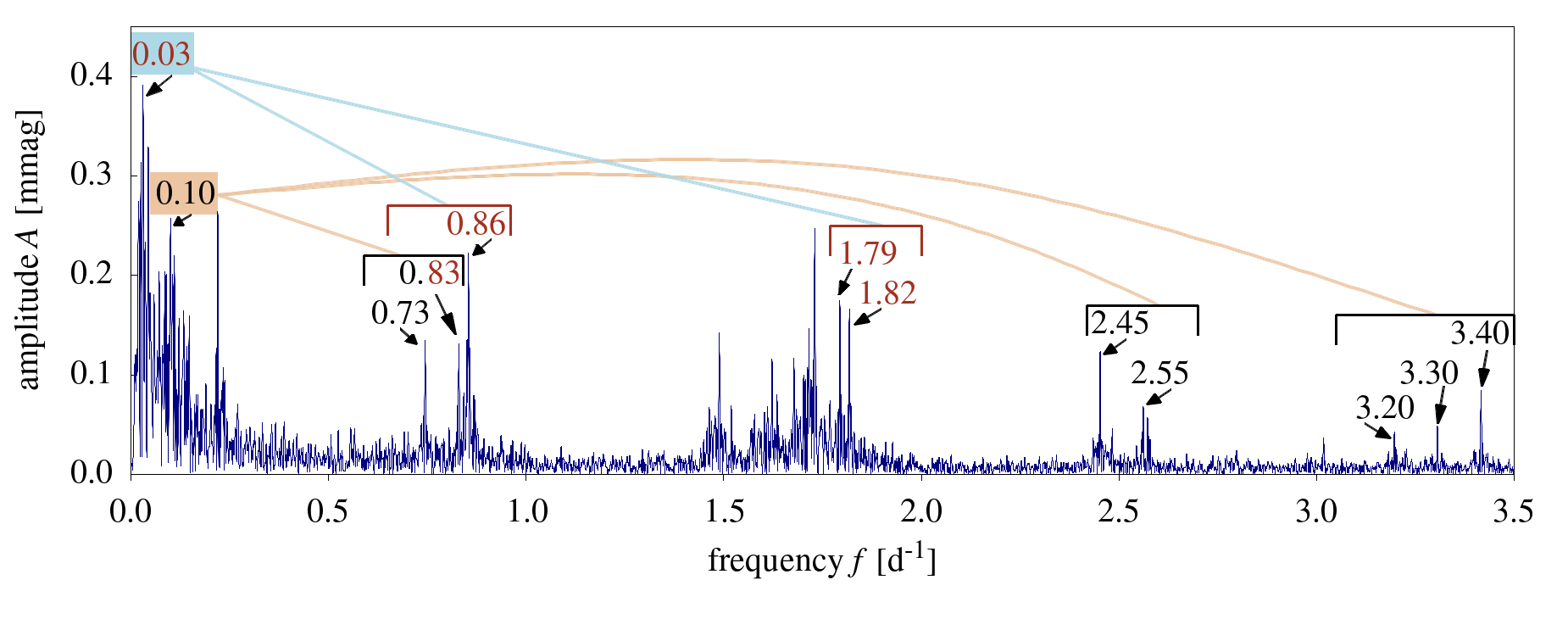}
\begin{minipage}{12cm}
\centering
\caption{Power spectrum of KIC 9715425 in the precursor phase after five prewhitening steps.  The difference frequencies at 0.03 and 0.10\,d$^{-1}$ are associated with several pairs of parent frequencies (as labelled).}
\label{power_spectrum_diff_f}
\end{minipage}
\end{figure}

Although a single pulsation mode may not supply sufficient energy and angular momentum to drive a mass-loss event, in this scenario, several modes may interact (combine and couple), given the large number of modes present in the power spectra (see Fig.~\ref{power_spectrum_diff_f}).  The dominant pattern appears to be governed by multi-instant difference frequencies $f_\mathrm{diff} =|f_i-f_j|$ from nonlinear mode coupling \citep{Rivinius1998ASPC..135..343R, Richardson2021MNRAS.508.2002R}.  These difference frequencies are too low to correspond to either pulsation or rotation, yet they often have remarkably high amplitudes in power spectra (see Fig.~\ref{power_spectrum_diff_f}).  The superposition of closely spaced modes can produce modulation envelopes with higher amplitudes and longer-lasting phase alignment.  Such constructive superposition may enhance angular momentum transport and trigger mass-loss events.

\begin{figure}[h!]
\centering
\includegraphics[width=15.3cm]{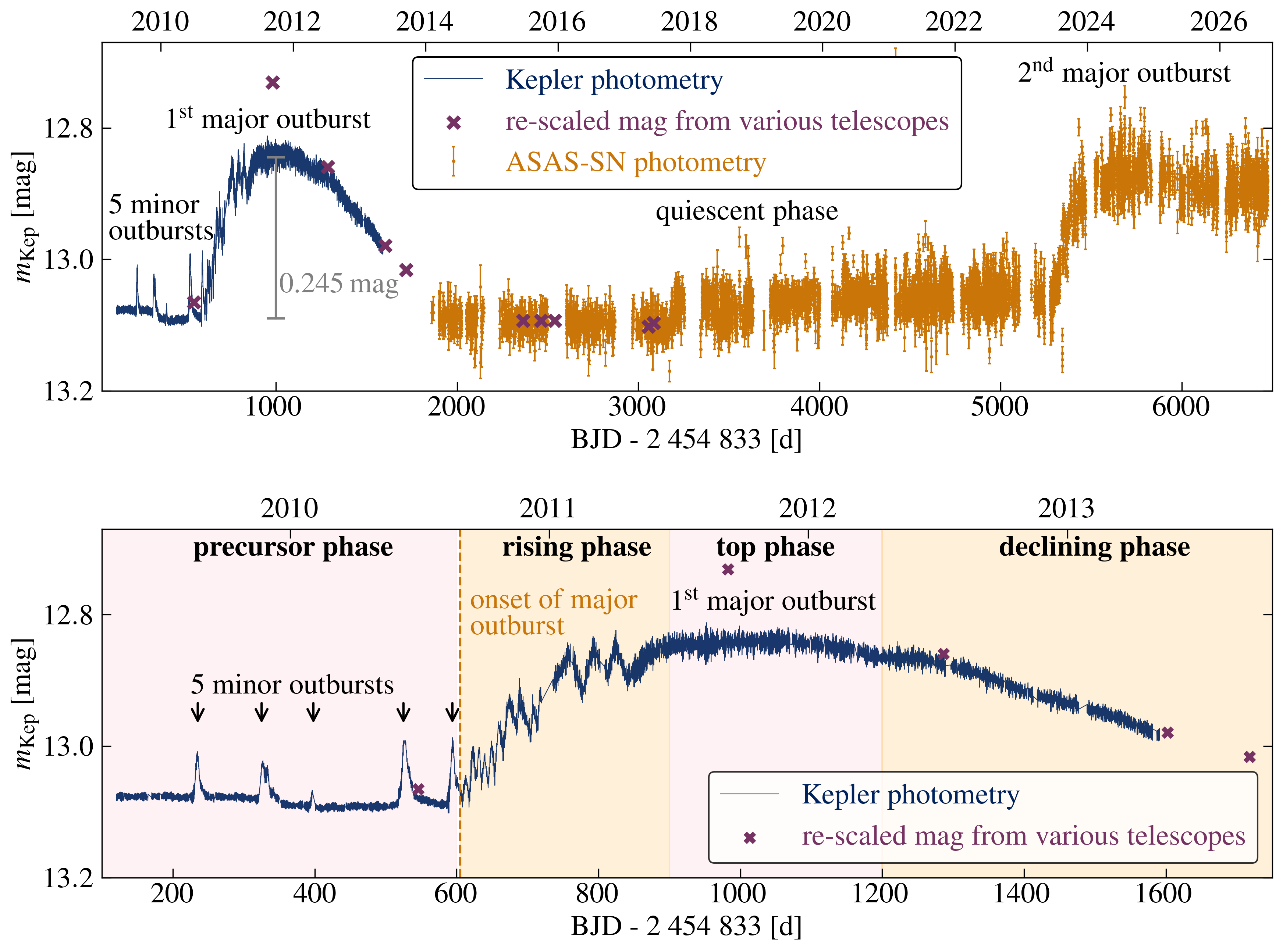}
\begin{minipage}{12cm}
\centering
\caption{Top: Light curve of KIC 9715425 from Kepler and ASAS-SN.  Bottom: Zoomed view of the Kepler data, divided into four phases used for the pulsation analysis: precursor, rising, top, and declining.  The precursor phase contains five minorOs, followed by the majorO.  
}
\label{LC}
\end{minipage}
\end{figure}

\section{16-year light curve of KIC 9715425}

KIC 9715425 ($m_\mathrm{quiescence} = 13.09$\,mag) is an excellent target for studying the link between pulsations and mass loss because of the existing long-term photometry from the Kepler \citep{Kepler2010Sci...327..977B} and ASAS-SN \citep{ASAS-SN2017PASP..129j4502K}.  The star was photometrically identified as a classical Be star in the Kepler database and later confirmed spectroscopically \citep{Gao2025A&A...694A.131G}.  KIC 9715425 is viewed nearly pole-on \citep[inclination $i = 20.9$\,$\circ$,][]{Gao2025A&A...694A.131G}; therefore, our line of sight does not pass through the densest part of the circumstellar disc.  According to the~VDD model, an outburst (brightening of a star) indicates that material has been lifted into the circumstellar disc.  Several outbursts were captured by ASAS-SN and Kepler observations.

The 16-year light curve is shown in Fig.~\ref{LC}, top.  During the four years of Kepler observations, the star underwent five minor outbursts (minorOs), each lasting about 15 to 20\,d and having amplitudes between 20 and 90\,mmag.  These were followed by a major outburst (majorO) lasting approximately three years.  The ASAS-SN data then cover the quiescent phase and a~second major outburst, occurring nearly 13 years after the first one.  The two major outbursts have similar shapes, but the second one lacks the preceding minor outbursts. Despite the higher scatter in the ASAS-SN data, 0.1\,mag brightenings would have been detectable.  It therefore remains unclear whether these minor outbursts were precursors to the major outburst.

\begin{figure}[h!]
\centering
\includegraphics[width=15.3cm]{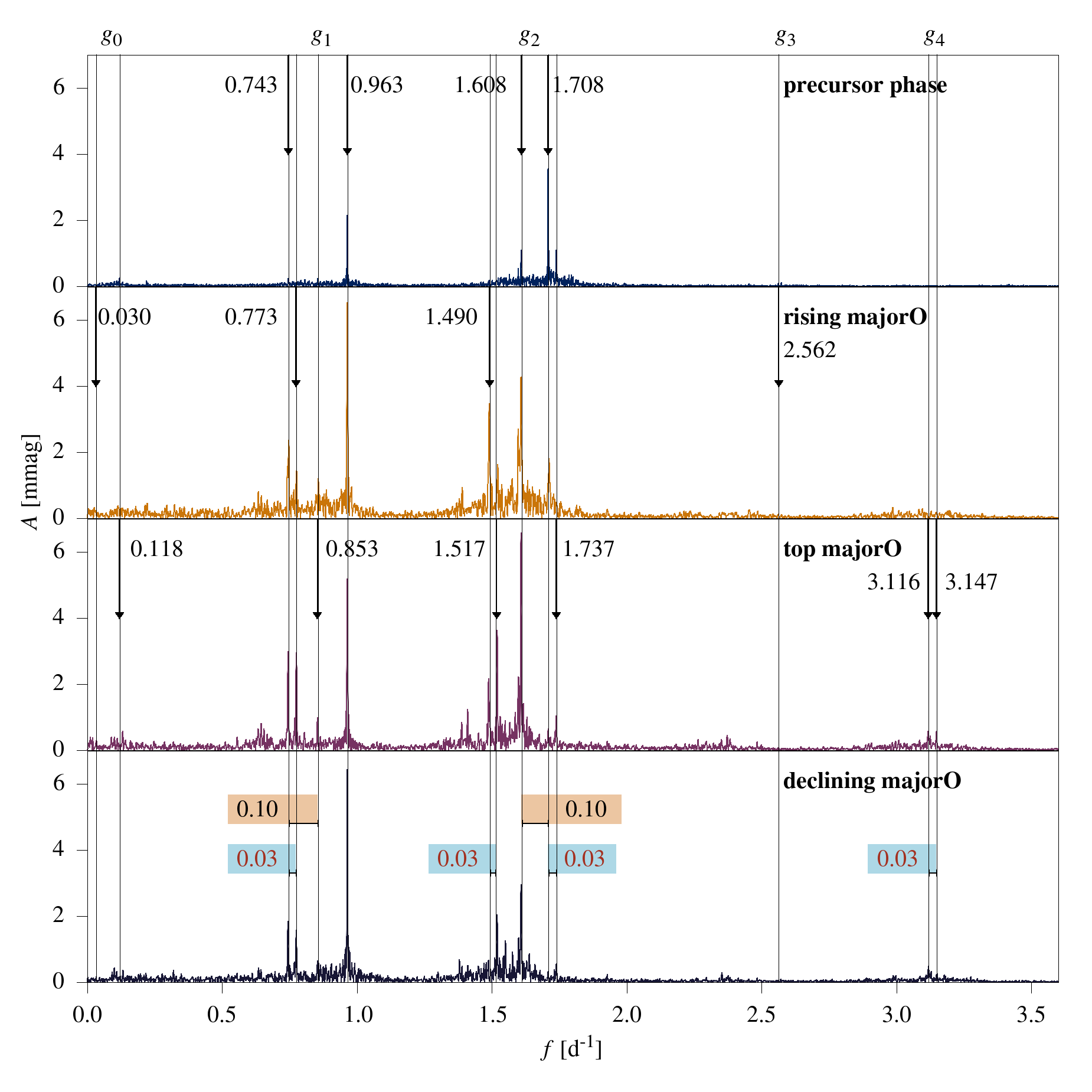}
\begin{minipage}{12cm}
\centering
\caption{Power spectra of the four phases of the Kepler light curve.  The two main difference frequencies, at 0.03 and 0.10\,d$^{-1}$, recur as difference frequencies between the strongest pulsation modes.}
\label{power_spectra}
\end{minipage}
\end{figure}

\section{Analysis of the power spectra}

For the pulsation analysis, we used the high-resolution and high-precision Kepler data and divided the light curve into four phases (see Fig.~\ref{LC}, bottom): precursor phase, rising phase, top phase, and declining phase.  We analysed each phase separately using \texttt{SigSpec} \citep{Reegen2011CoAst.163....3R}, which detects periodic signals in unevenly sampled data.  \texttt{SigSpec} evaluates the significance of detected frequencies, providing a probability-based measure of how unlikely it is that a signal at a given frequency arises from white noise.  The significance is defined as
\begin{equation}
    \mathrm{sig}(A) := -\log \left[\Phi_\mathrm{FA}(A)\right],
\end{equation}
where $A$ stands for amplitude and $\Phi_\mathrm{FA}$ denotes the false-alarm probability.  For instance, $\mathrm{sig}(A) = 10$ corresponds to a false-alarm probability of $10^{-10}$, meaning that such a signal would arise from noise in approximately one out of $10^{10}$ cases.

The power spectra obtained from the four time-series analyses (see Fig.~\ref{power_spectra}) revealed a rich forest of discrete frequencies, which we interpret as stellar NRPs, the rotation frequency and its harmonics, and combination frequencies.  We also identify the five frequency groups $g_0$--$g_4$ commonly observed in Be stars \citep{Labadie-Bartz2020svos.conf..137L}.

\subsection{Rotation frequency}
\begin{figure}[h]
\centering
\includegraphics[width=15.3cm]{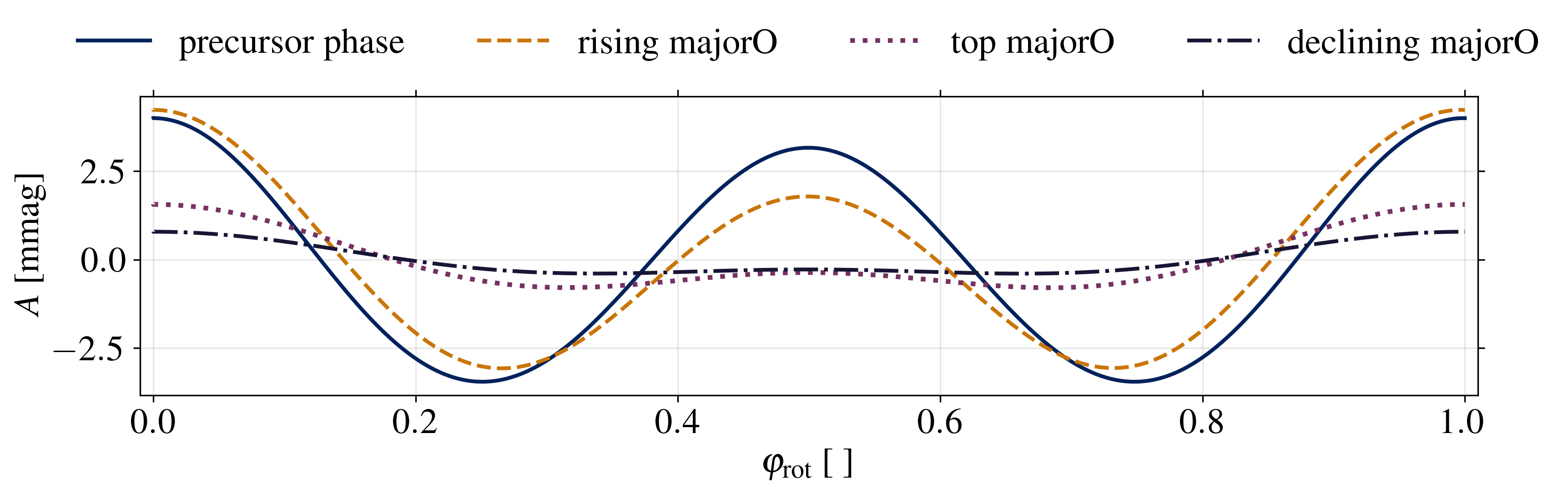}
\begin{minipage}{12cm}
\centering
\caption{Phase-folded (with $P_\mathrm{rot} = 1/0.853$\,d) reconstructed rotational signal obtained from $f_\mathrm{rot}$ and its harmonics.  As shown in Fig.~\ref{power_spectra}, for the four phases, respectively, the amplitudes of $f_\mathrm{rot}$ are 0.2, 1.2, 1.0, and 0.5\,mmag, while those of $2f_\mathrm{rot}$ are 3.3, 2.0, 0.5, 0.3\,mmag.  Thus, the~first harmonic dominates during the precursor phase and rising majorO, whereas the fundamental rotational component dominates during the top majorO and declining majorO.
}
\label{rotation}
\end{minipage}
\end{figure}

First, we identified the rotation frequency $f_\mathrm{rot}$ from the precursor phase.  The strongest peak is at 1.708\,d$^{-1}$.  After prewhitening this peak, the associated side peaks disappear, indicating that this is the first harmonic of the rotation frequency, $2f_\mathrm{rot}$.  The fundamental rotation frequency is therefore $f_\mathrm{rot} = 0.853$\,d$^{-1}$, with additional harmonics $3f_\mathrm{rot} = 2.56$\,d$^{-1}$ and $4f_\mathrm{rot} = 3.41$\,d$^{-1}$.  The~presence of multiple harmonics and side peaks around the first harmonic is consistent with rotational modulation, whereas this is not common for NRP frequencies of Be stars.  The rotational signal exhibits a double-wave profile, consistent with surface inhomogeneities (see Fig.~\ref{rotation}).  During the precursor phase, the first harmonic dominates.  During the top and declining phases, the amplitude of the fundamental rotation frequency increases relative to that of the first harmonic, making the double-wave pattern less pronounced.  Assuming $R_\mathrm{eq} = 8.3$\,R$_\odot$ and $i = 20.9\,^\circ$ \citep{Gao2025A&A...694A.131G}, our $f_\mathrm{rot} = 0.853$\,d$^{-1}$ gives the projected equatorial velocity $V_\mathrm{eq} \sin i = 128$\,km\,s\,$^{-1}$ consistent with $V_\mathrm{eq} \sin i = (122\pm 12)$\,km\,s$^{-1}$ determined by \citet{Hanes2019AJ....157..129H} from a KPNO spectrum.

\subsection{`Starquake' in the power spectrum}
\begin{figure}[h]
\centering
\includegraphics[width=15.3cm]{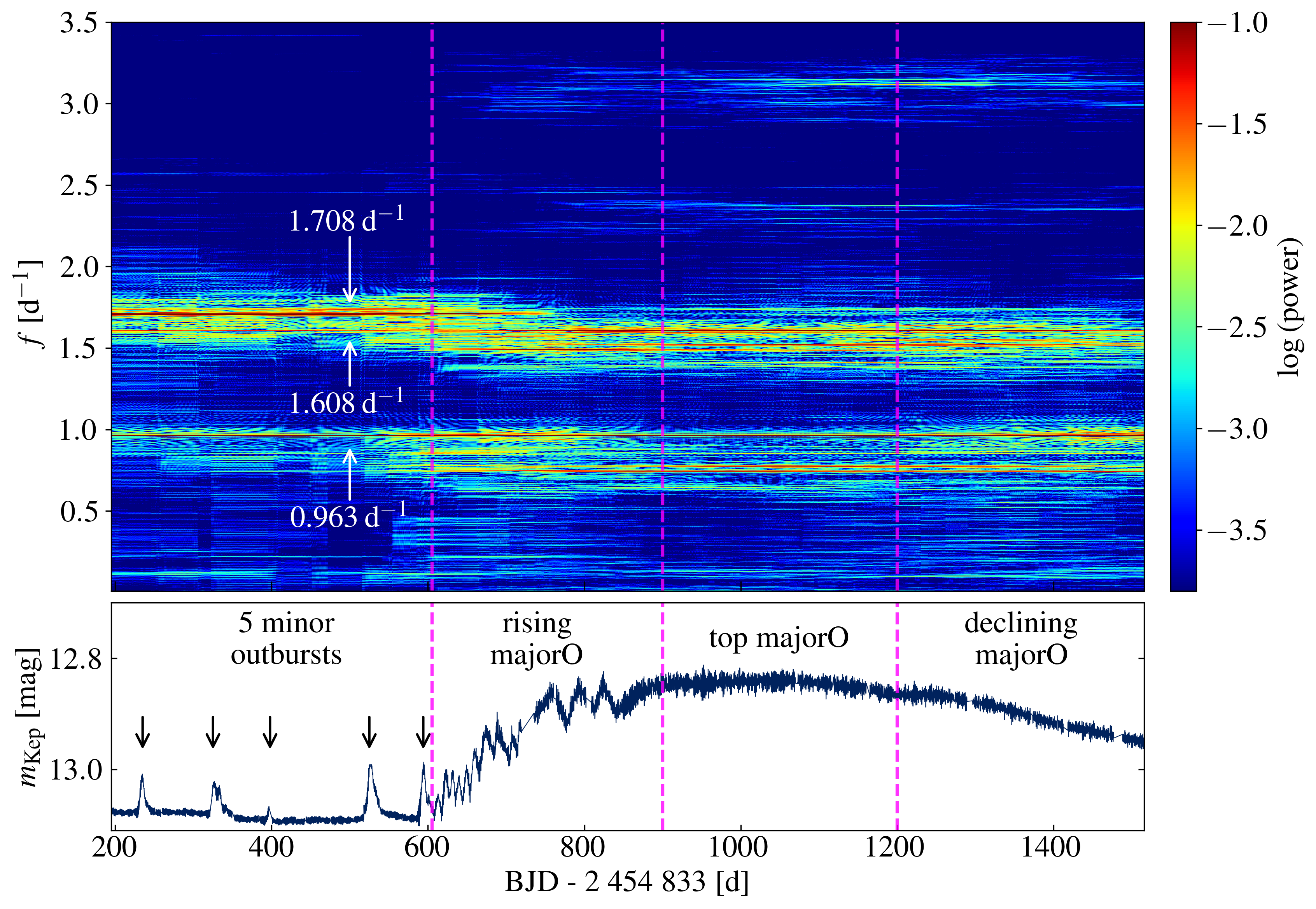}
\begin{minipage}{12cm}
\centering
\caption{Time–frequency map of the Kepler light curve, showing the strongest detected frequencies.  At approximately 600\,d, a sudden increase in the number and amplitude of frequencies produces the `starquake' pattern, possibly associated with the excitation of Rossby waves.
}
\label{map_starquake}
\end{minipage}
\end{figure}

We computed power spectra using 120-d sliding windows across the detrended Kepler light curve.  Fig.~\ref{map_starquake} shows the temporal evolution of the detected frequencies, colour-coded according to the logarithm of their power.  

During the precursor phase, only a few strong frequencies were present at 1.708, 1.608, and 0.963\,d$^{-1}$.  At the onset of the major outburst, many existing modes increased in amplitude, and numerous new frequencies appeared.  This sudden appearance and amplification of frequencies resembles a `starquake'.  The total power increases in all five frequency groups.  Throughout all phases, the strongest and most persistent signal is the 0.96\,d$^{-1}$ frequency, which is the NRP mode with the highest power.

\subsection{Minor outbursts}
\begin{figure}[h!]
\centering
\includegraphics[width=15.3cm]{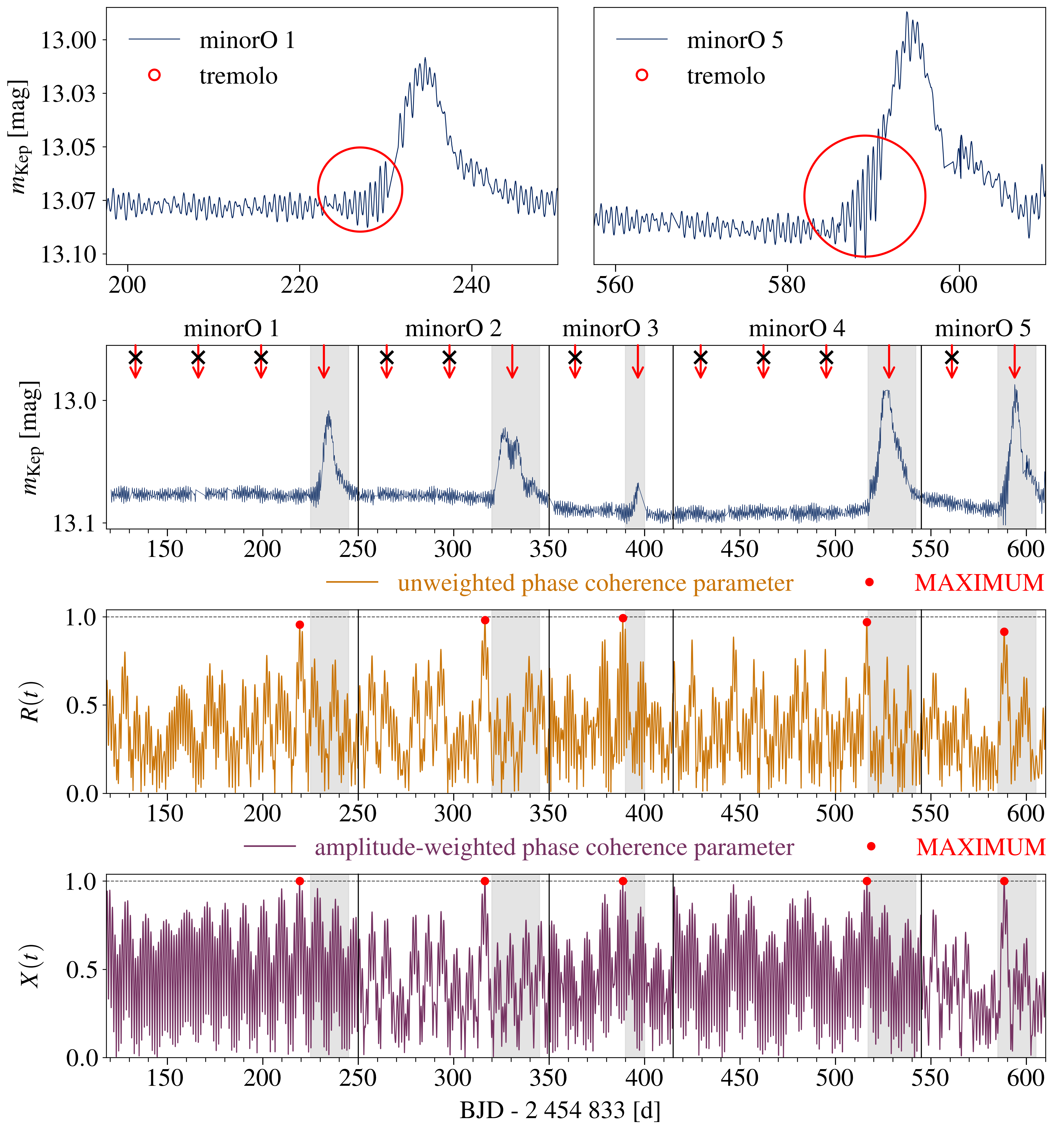}
\begin{minipage}{12cm}
\centering
\caption{Top panel: Zoomed view of `tremolos' during two minor outbursts (examples, each minorO was preceded by, or coincided with, a tremolo).  Second panel: Precursor phase showing five minorOs (grey regions).  Third and bottom panel: Unweighted and amplitude-weighted phase coherence parameters (from the most dominant modes) in time.  Red points mark maxima near unity (meaning that the modes are in phase).  They always preceded the times when minorOs reached their maximum. 
}
\label{tremolos_proceedings_combined}
\end{minipage}
\end{figure}

The five minorOs in the precursor phase are not randomly distributed: they occur near the~multiples of the period corresponding to the 0.0304\,d$^{-1}$ frequency that coincide with `tremolos', short intervals of increased photometric variability (Fig.~\ref{tremolos_proceedings_combined}, top panel).  The precursor phase of the Kepler light curve exhibits beating patterns between the minorOs.  A beat must become sufficiently strong, i.e., the contributing modes must become more nearly phase-aligned, to produce a `tremolo'.  Thus, some expected outburst windows are skipped when the corresponding `tremolo' is weak or absent (Fig.~\ref{tremolos_proceedings_combined}, second panel).

We therefore investigated whether outbursts occur when the dominant modes become phase-aligned to understand why some possible outburst windows led to outbursts (red arrows in Fig.~\ref{tremolos_proceedings_combined}) and others did not (crossed red arrows in Fig.~\ref{tremolos_proceedings_combined}).  In the first test, we computed both unweighted $R(t)$ and amplitude-weighted $X(t)$ phase coherence parameters
\begin{equation}
X(t)=
\frac{
\left|
\sum_{i=1}^{N}
A_i e^{\,i(2\pi f_i(t-T_0)+\phi_i)}
\right|
}
{
\max_t
\left|
\sum_{i=1}^{N}
A_i e^{\,i(2\pi f_i(t-T_0)+\phi_i)}
\right|
}, \quad
R(t)=
\frac{1}{N}
\left|
\sum_{i=1}^{N}
e^{\,i(2\pi f_i(t-T_0)+\phi_i)}
\right|,
\end{equation}
where $A_i$, $f_i$, and $\phi_i$ are the amplitude, frequency, and phase of the $i$-th mode, respectively, $N$ is the number of modes, and $T_0$ is the reference time.  Values near unity indicate strong phase alignment.

The temporal course of the phase coherence parameters is shown in the last two panels of Fig.~\ref{tremolos_proceedings_combined}.  Phase alignment is observed before or near the onset of all five minorOs.  For earlier times, the dominant frequencies are not sufficiently phase-aligned.  Sometimes, the coherence parameter is higher before the potential windows, but not enough.  Overall, this test shows that the dominant pulsation modes become phase-aligned before the minor outbursts, and there is no significant phase alignment in the gaps between the minorOs.

In the second test, we examined whether nonlinear mode coupling, traced by difference frequencies, varies during outbursts.  Using the detrended Kepler light curve, we analysed the pulsations in 30-day sliding windows and calculated the complex residuals $R$ between the observed difference frequency $f_\mathrm{diff}$ (amplitude $A_\mathrm{diff}$ and phase $\phi_\mathrm{diff}$) and the difference frequency predicted from its parent frequencies $f_1$ and $f_2$ (amplitudes $A_1$, $A_2$ and phases $\phi_1$, $\phi_2$) as
\begin{equation}
R =A_{\mathrm{diff}} e^{i\phi_{\mathrm{diff}}}-\sqrt{A_1 A_2}\, e^{i(\phi_1 - \phi_2)}.
\end{equation}

\begin{figure}[h]
\centering
\includegraphics[width=15cm]{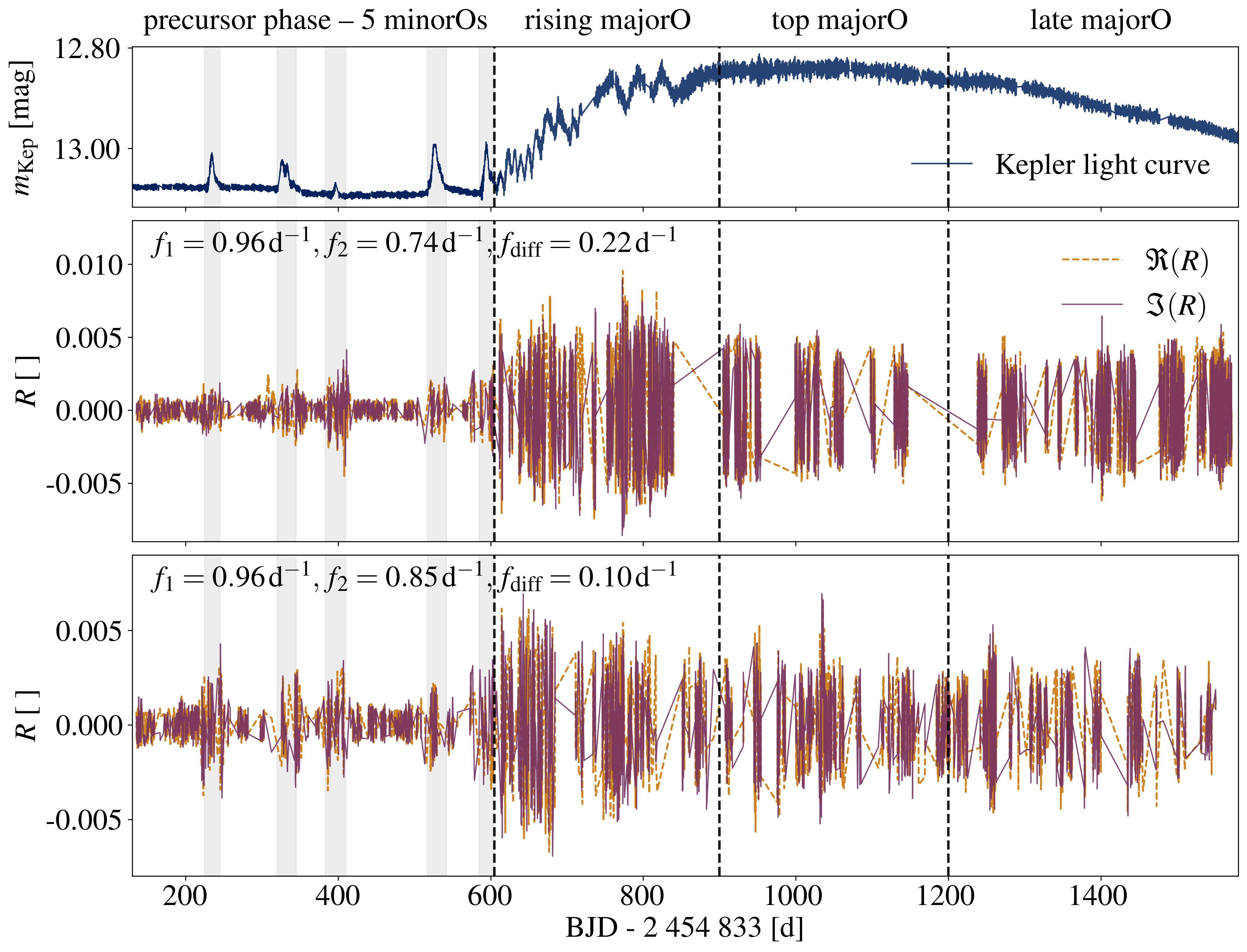}
\begin{minipage}{12cm}
\centering
\caption{Complex residuals between the observed $f_\mathrm{diff}$ signal and the~difference signal predicted from its parent frequencies versus time.  The~first tested frequency pair consists of two pulsation modes, whereas the second includes the rotation frequency (0.85\,d$^{-1}$), suggesting coupling between pulsation and rotation and indicating that rotation may play a role in the mass-loss process.
}
\label{coupling_proceedings}
\end{minipage}
\end{figure}

Fig.~\ref{coupling_proceedings} shows the temporal evolution of the residuals.  The residuals increased during both minor and major outbursts, most strongly during the `starquake', suggesting that mode coupling becomes less stable as amplitudes and phases vary.  After an outburst, the mode coupling returned to a relatively stable state. This recovery occurred more rapidly after minorOs and more slowly after the majorO.

\subsection{Most significant frequencies}
The most significant frequencies, their amplitude variations, and their suggested interpretations are listed in Table~\ref{f_table}.  The most persistent and almost always strongest frequency is the~NRP at 0.963\,d$^{-1}$.  This frequency also contributed to the formation of all the `tremolos'.

\begin{table}[h!]
\centering
\begin{minipage}{160mm}  
\centering
\caption{Most significant frequencies identified across the four phases of the Kepler light curve.}
\label{f_table}
\vspace{1mm}
\end{minipage}
\begin{tabular}{ccc}
\hline\noalign{\smallskip}
$f$ [d$^{-1}$]  & amplitude variations across phases                & interpretation  \\
\noalign{\smallskip}\hline\noalign{\smallskip}
$^*$0.963       & correlated with the light curve                   & strongest NRP\\
$^*$1.708       & sensitive (higher) to minorOs                     & $2 f_\mathrm{rot}$ (the first harmonic of rotation) \\
$^*$1.608       & highest at the top majorO                         & parent $f$ of 0.10, producing `tremolos' \\
1.737           & highest at minorOs                                & parent $f$ of 0.0304, producing `tremolos' \\
0.853           & highest during the rising majorO                      & rotation frequency $f_\mathrm{rot}$ \\
1.598           & highest at the top majorO                         & combination $f$, e.g., $3 \times 0.8534 - 0.9630$\\
1.519           & varies with 0.0304 in declining phase             & parent of 0.0304 and 0.10 \\
\noalign{\smallskip}\hline\noalign{\smallskip}
0.0304          &                                                   & determines the possible times of minorOs \\
0.10            &                                                   & appears to pump mass in rising majorO \\
\noalign{\smallskip}\hline\noalign{\smallskip}
\end{tabular}
\vspace{1mm}
\raggedright
\footnotesize
\textit{Note.} $^*$ The main pre-`starquake' frequencies.
\end{table}

\subsection{Summary and conclusions}

Owing to the high-precision Kepler photometry, KIC 9715425 provides an exceptionally informative dataset for studying NRPs in classical Be stars.  The Kepler observations captured five minor outbursts as well as one major outburst.  The analysis of these observations reveals an~evolving network of pulsation frequencies.  Their phase alignments and difference frequencies are closely associated with discrete mass-loss outbursts.  

The times of the minor outbursts are separated by integer multiples of the period corresponding to the 0.0304\,d$^{-1}$ frequency that are preceded by, or coincide with, `tremolos', produced by the phase alignment of the dominant pulsation modes.  The onset of the major outburst is accompanied by a strong reorganisation of the pulsation spectrum, including amplitude growth of existing modes and the appearance of numerous new frequencies, producing a~time-frequency pattern resembling a `starquake', which may indicate the excitation of numerous Rossby waves.  A second major outburst occurred nearly 13 years later and was captured by ASAS-SN. Although its shape closely resembles that of the first, it was not preceded by a~similar series of minor outbursts.

Overall, the observed correlation between pulsation-mode phase alignment and mass-loss events provides evidence for a pulsation-driven contribution to mass loss.  We suggest that this is a symptomatic description of the Be phenomenon more broadly.  Our future work will investigate other Be stars to determine how common `starquakes' are, what causes them, and whether pulsation-driven mass loss is a key trigger of the Be phenomenon.

\begin{acknowledgments}
This paper uses data collected by the \emph{Kepler} mission and obtained from the MAST data archive at the Space Telescope Science Institute (STScI).  Funding for the \emph{Kepler} mission is provided by the NASA Science Mission Directorate.
We also thank the ASAS-SN team for making their light curves publicly available through Sky Patrol V2.0. This research
has made use of NASA’s Astrophysics Data System
Bibliographic Services. 
AO acknowledges support from the University of Liège under the Special Funds for Research, IPD-STEMA Programme.
JLB acknowledges support from the European Union (ERC, MAGNIFY, Project 101126182). Views and opinions expressed are however those of the author(s) only and do not necessarily reflect those of the European Union or the European Research Council. Neither the European Union nor the granting authority can be held responsible for them.
\end{acknowledgments}

\begin{furtherinformation}
\begin{orcids}
\orcid{0000-0002-3985-4463}{Alžběta}{Oplištilová}
\orcid{0000-0003-1637-9679}{Dietrich}{Baade}
\orcid{0000-0003-1013-5243}{Thomas}{Rivinius}
\orcid{0000-0002-2919-6786}{Jonathan}{Labadie-Bartz}
\end{orcids}

\begin{authorcontributions}
AO: formal analysis, methodology, visualization, writing – original draft;
DB: conceptualisation, writing – review \& editing;
TR: methodology, resources;
JLB: resources;
QG: resources.
\end{authorcontributions}

\begin{conflictsofinterest}
The authors declare that there is no conflict of interest.
\end{conflictsofinterest}

\end{furtherinformation}



%

\bibliographystyle{bullsrsl-en}

\bibliography{AOPLISTILOVA}

@ARTICLE{Labadie-Bartz2022AJ....163..226L,
       author = {{Labadie-Bartz}, Jonathan and {Carciofi}, Alex C. and {Henrique de Amorim}, Tajan and {Rubio}, Amanda and {Luiz Figueiredo}, Andr{\'e} and {Ticiani dos Santos}, Pedro and {Thomson-Paressant}, Keegan},
        title = "{Classifying Be Star Variability With TESS. I. The Southern Ecliptic}",
      journal = {AJ},
         year = 2022,
        month = may,
       volume = {163},
       number = {5},
          eid = {226},
        pages = {226},
          doi = {10.3847/1538-3881/ac5abd},
archivePrefix = {arXiv},
       eprint = {2010.13905},
 primaryClass = {astro-ph.SR},
       adsurl = {https://ui.adsabs.harvard.edu/abs/2022AJ....163..226L}
}

@ARTICLE{Rivinius2013A&ARv..21...69R,
       author = {{Rivinius}, Thomas and {Carciofi}, Alex C. and {Martayan}, Christophe},
        title = "{Classical Be stars. Rapidly rotating B stars with viscous Keplerian decretion disks}",
      journal = {A\&ARv},
         year = 2013,
        month = oct,
       volume = {21},
          eid = {69},
        pages = {69},
          doi = {10.1007/s00159-013-0069-0},
archivePrefix = {arXiv},
       eprint = {1310.3962},
 primaryClass = {astro-ph.SR},
       adsurl = {https://ui.adsabs.harvard.edu/abs/2013A&ARv..21...69R}
}

@ARTICLE{Baade2016A&A...588A..56B,
       author = {{Baade}, D. and {Rivinius}, Th. and {Pigulski}, A. and {Carciofi}, A.~C. and {Martayan}, Ch. and {Moffat}, A.~F.~J. and {Wade}, G.~A. and {Weiss}, W.~W. and {Grunhut}, J. and {Handler}, G. and {Kuschnig}, R. and {Mehner}, A. and {Pablo}, H. and {Popowicz}, A. and {Rucinski}, S. and {Whittaker}, G.},
        title = "{Short-term variability and mass loss in Be stars. I. BRITE satellite photometry of {\ensuremath{\eta}} and {\ensuremath{\mu}} Centauri}",
      journal = {A\&A},
         year = 2016,
        month = apr,
       volume = {588},
          eid = {A56},
        pages = {A56},
          doi = {10.1051/0004-6361/201528026},
archivePrefix = {arXiv},
       eprint = {1602.01744},
 primaryClass = {astro-ph.SR},
       adsurl = {https://ui.adsabs.harvard.edu/abs/2016A&A...588A..56B}
}

@INPROCEEDINGS{Baade2018pas8.conf...69B,
       author = {{Baade}, Dietrich and {Rivinius}, Thomas and {Pigulski}, Andrzej and {Panoglou}, Despina and {Carciofi}, Alex and {Handler}, Gerald and {Kuschnig}, Rainer and {Martayan}, Christophe and {Mehner}, Andrea and {Moffat}, Anthony F.~J. and {Pablo}, Herbert and {Popowicz}, Adam and {Rucinski}, Slavek M. and {Wade}, Gregg A. and {Weiss}, Werner W. and {Zwintz}, Konstanze},
        title = "{BRITEning up the Be Phenomenon}",
    booktitle = {3rd BRITE Science Conference},
         year = 2018,
       editor = {{Wade}, Gregg A. and {Baade}, Dietrich and {Guzik}, Joyce A. and {Smolec}, Rados{\l}aw},
       volume = {8},
        month = aug,
        pages = {69-76},
          doi = {10.48550/arXiv.1708.08413},
archivePrefix = {arXiv},
       eprint = {1708.08413},
 primaryClass = {astro-ph.SR},
       adsurl = {https://ui.adsabs.harvard.edu/abs/2018pas8.conf...69B}
}

@ARTICLE{Baade2018A&A...620A.145B,
       author = {{Baade}, D. and {Pigulski}, A. and {Rivinius}, Th. and {Wang}, L. and {Martayan}, Ch. and {Handler}, G. and {Panoglou}, D. and {Carciofi}, A.~C. and {Kuschnig}, R. and {Mehner}, A. and {Moffat}, A.~F.~J. and {Pablo}, H. and {Rucinski}, S.~M. and {Wade}, G.~A. and {Weiss}, W.~W. and {Zwintz}, K.},
        title = "{Short-term variability and mass loss in Be stars. IV. Two groups of closely spaced, approximately equidistant frequencies in three decades of space photometry of {\ensuremath{\nu}} Puppis (B7-8 IIIe)}",
      journal = {A\&A},
         year = 2018,
        month = dec,
       volume = {620},
          eid = {A145},
        pages = {A145},
          doi = {10.1051/0004-6361/201834161},
archivePrefix = {arXiv},
       eprint = {1808.10254},
 primaryClass = {astro-ph.SR},
       adsurl = {https://ui.adsabs.harvard.edu/abs/2018A&A...620A.145B}
}

@INPROCEEDINGS{Baade_Rivinius2020svos.conf...35B,
       author = {{Baade}, D. and {Rivinius}, T.},
        title = "{The demystification of classical Be stars through space photometry}",
    booktitle = {Stars and their Variability Observed from Space},
         year = 2020,
       editor = {{Neiner}, C. and {Weiss}, W.~W. and {Baade}, D. and {Griffin}, R.~E. and {Lovekin}, C.~C. and {Moffat}, A.~F.~J.},
        month = jan,
        pages = {35-38},
       adsurl = {https://ui.adsabs.harvard.edu/abs/2020svos.conf...35B}
}

@ARTICLE{Kurtz2015MNRAS.450.3015K,
       author = {{Kurtz}, Donald W. and {Shibahashi}, Hiromoto and {Murphy}, Simon J. and {Bedding}, Timothy R. and {Bowman}, Dominic M.},
        title = "{A unifying explanation of complex frequency spectra of {\ensuremath{\gamma}} Dor, SPB and Be stars: combination frequencies and highly non-sinusoidal light curves}",
      journal = {MNRAS},
         year = 2015,
        month = jul,
       volume = {450},
       number = {3},
        pages = {3015-3029},
          doi = {10.1093/mnras/stv868},
archivePrefix = {arXiv},
       eprint = {1504.04245},
 primaryClass = {astro-ph.SR},
       adsurl = {https://ui.adsabs.harvard.edu/abs/2015MNRAS.450.3015K}
}

@ARTICLE{Vieira2017MNRAS.464.3071V,
       author = {{Vieira}, R.~G. and {Carciofi}, A.~C. and {Bjorkman}, J.~E. and {Rivinius}, Th. and {Baade}, D. and {R{\'\i}mulo}, L.~R.},
        title = "{The life cycles of Be viscous decretion discs: time-dependent modelling of infrared continuum observations}",
      journal = {MNRAS},
         year = 2017,
        month = jan,
       volume = {464},
       number = {3},
        pages = {3071-3089},
         note = {\doi{10.1093/mnras/stw2542}},
archivePrefix = {arXiv},
       eprint = {1707.02861},
 primaryClass = {astro-ph.SR},
       adsurl = {https://ui.adsabs.harvard.edu/abs/2017MNRAS.464.3071V}
}

@ARTICLE{Rimulo2018MNRAS.476.3555R,
       author = {{R{\'\i}mulo}, L.~R. and {Carciofi}, A.~C. and {Vieira}, R.~G. and {Rivinius}, Th and {Faes}, D.~M. and {Figueiredo}, A.~L. and {Bjorkman}, J.~E. and {Georgy}, C. and {Ghoreyshi}, M.~R. and {Soszy{\'n}ski}, I.},
        title = "{The life cycles of Be viscous decretion discs: fundamental disc parameters of 54 SMC Be stars}",
      journal = {MNRAS},
         year = 2018,
        month = may,
       volume = {476},
       number = {3},
        pages = {3555-3579},
         note = {\doi{10.1093/mnras/sty431}},
archivePrefix = {arXiv},
       eprint = {1802.07641},
 primaryClass = {astro-ph.SR},
       adsurl = {https://ui.adsabs.harvard.edu/abs/2018MNRAS.476.3555R}
}

@INPROCEEDINGS{Rivinius1998ASPC..135..343R,
       author = {{Rivinius}, Th. and {Baade}, D. and {Štefl}, S. and {Stahl}, O. and {Wolf}, B. and {Kaufer}, A.},
        title = "{Multiperiodic Line-profile Variability and a Tentative Ephemeris for Line-Emission Outbursts of the Be Star MU CEN}",
    booktitle = {A Half Century of Stellar Pulsation Interpretation},
         year = 1998,
       editor = {{Bradley}, Paul A. and {Guzik}, Joyce A.},
       series = {Astronomical Society of the Pacific Conference Series},
       volume = {135},
        month = jan,
        pages = {343},
       adsurl = {https://ui.adsabs.harvard.edu/abs/1998ASPC..135..343R}
}

@ARTICLE{Richardson2021MNRAS.508.2002R,
       author = {{Richardson}, Noel D. and {Thizy}, Olivier and {Bjorkman}, Jon E. and {Carciofi}, Alex and {Rubio}, Amanda C. and {Thomas}, Joshua D. and {Bjorkman}, Karen S. and {Labadie-Bartz}, Jonathan and {Genaro}, Matheus and {Wisniewski}, John P. and {Wang}, Luqian and {Gies}, Douglas R. and {Chojnowski}, S. Drew and {Daly}, Andrea and {Edwards}, Thompson and {Fowler}, Carlie and {Gullingsrud}, Allison D. and {Habel}, Nolan and {James}, David J. and {Kehoe}, Emily and {Kuchta}, Heidi and {Lane}, Alexis and {Miroshnichenko}, Anatoly and {Mishra}, Ashish and {Pablo}, Herbert and {Peploski}, Maurice and {Pepper}, Joshua and {Rodriguez}, Joseph E. and {Siverd}, Robert J. and {Stassun}, Keivan G. and {Stevens}, Daniel J. and {Trucks}, Jesica L. and {Windsor}, James and {Wood}, Mackenna and {Bertrand}, {\'E}tienne and {Broussat}, Jean-Jacques and {Bryssinck}, Erik and {Buil}, Christian and {Charbonnel}, St{\'e}phane and {de Bruin}, Arnold and {Daglen}, Joe and {Desnoux}, Valerie and {Dull}, James and {Garde}, Olivier and {Graham}, Keith and {Gurney}, Kevin and {Halsey}, Alun and {Fosanelli}, Patrik and {Guarro Fl{\'o}}, Joan and {Houpert}, Franck and {James}, Foster and {Kreider}, Christian and {Leadbeater}, Robin and {Lester}, Tim and {Li}, Dong and {Maetz}, Alain and {Stiewing}, Albert and {Somogyi}, Peter and {Terry}, Jean-No{\"e}l and {Ubaud}, St{\'e}phane and {Waldschlaeger}, Ulrich},
        title = "{Outbursts and stellar properties of the classical Be star HD 6226}",
      journal = {MNRAS},
         year = 2021,
        month = dec,
       volume = {508},
       number = {2},
        pages = {2002-2018},
         note = {\doi{10.1093/mnras/stab2759}},
archivePrefix = {arXiv},
       eprint = {2109.11026},
 primaryClass = {astro-ph.SR},
       adsurl = {https://ui.adsabs.harvard.edu/abs/2021MNRAS.508.2002R}
}

@ARTICLE{Gao2025A&A...694A.131G,
       author = {{Gao}, Qing and {Wang}, Wei and {Baade}, Dietrich and {Liu}, Jifeng and {Rivinius}, Thomas and {Arcos}, Catalina and {de Almeida}, Elisson S.~G. and {Yuan}, Hailong and {Bai}, Yu and {Jankov}, Slobodan and {Hadjara}, Massinissa and {Bai}, Zhongrui and {Zhang}, Haotong and {de Amorim}, Tajan H. and {Wu}, Yue and {Townsend}, Richard H.~D. and {Carciofi}, Alex C. and {N{\'e}meth}, P{\'e}ter and {Cur{\'e}}, Michel},
        title = "{A Be star that turned bright and blue during a major outburst}",
      journal = {A\&A},
         year = 2025,
        month = feb,
       volume = {694},
          eid = {A131},
        pages = {A131},
          doi = {10.1051/0004-6361/202452792},
       adsurl = {https://ui.adsabs.harvard.edu/abs/2025A&A...694A.131G}
}

@ARTICLE{Kepler2010Sci...327..977B,
       author = {{Borucki}, William J. and {Koch}, David and {Basri}, Gibor and {Batalha}, Natalie and {Brown}, Timothy and {Caldwell}, Douglas and {Caldwell}, John and {Christensen-Dalsgaard}, J{\o}rgen and {Cochran}, William D. and {DeVore}, Edna and {Dunham}, Edward W. and {Dupree}, Andrea K. and {Gautier}, Thomas N. and {Geary}, John C. and {Gilliland}, Ronald and {Gould}, Alan and {Howell}, Steve B. and {Jenkins}, Jon M. and {Kondo}, Yoji and {Latham}, David W. and {Marcy}, Geoffrey W. and {Meibom}, S{\o}ren and {Kjeldsen}, Hans and {Lissauer}, Jack J. and {Monet}, David G. and {Morrison}, David and {Sasselov}, Dimitar and {Tarter}, Jill and {Boss}, Alan and {Brownlee}, Don and {Owen}, Toby and {Buzasi}, Derek and {Charbonneau}, David and {Doyle}, Laurance and {Fortney}, Jonathan and {Ford}, Eric B. and {Holman}, Matthew J. and {Seager}, Sara and {Steffen}, Jason H. and {Welsh}, William F. and {Rowe}, Jason and {Anderson}, Howard and {Buchhave}, Lars and {Ciardi}, David and {Walkowicz}, Lucianne and {Sherry}, William and {Horch}, Elliott and {Isaacson}, Howard and {Everett}, Mark E. and {Fischer}, Debra and {Torres}, Guillermo and {Johnson}, John Asher and {Endl}, Michael and {MacQueen}, Phillip and {Bryson}, Stephen T. and {Dotson}, Jessie and {Haas}, Michael and {Kolodziejczak}, Jeffrey and {Van Cleve}, Jeffrey and {Chandrasekaran}, Hema and {Twicken}, Joseph D. and {Quintana}, Elisa V. and {Clarke}, Bruce D. and {Allen}, Christopher and {Li}, Jie and {Wu}, Haley and {Tenenbaum}, Peter and {Verner}, Ekaterina and {Bruhweiler}, Frederick and {Barnes}, Jason and {Prsa}, Andrej},
        title = "{Kepler Planet-Detection Mission: Introduction and First Results}",
      journal = {Science},
         year = 2010,
        month = feb,
       volume = {327},
       number = {5968},
        pages = {977},
          doi = {10.1126/science.1185402},
       adsurl = {https://ui.adsabs.harvard.edu/abs/2010Sci...327..977B}
}

@ARTICLE{ASAS-SN2017PASP..129j4502K,
       author = {{Kochanek}, C.~S. and {Shappee}, B.~J. and {Stanek}, K.~Z. and {Holoien}, T.~W.-S. and {Thompson}, Todd A. and {Prieto}, J.~L. and {Dong}, Subo and {Shields}, J.~V. and {Will}, D. and {Britt}, C. and {Perzanowski}, D. and {Pojma{\'n}ski}, G.},
        title = "{The All-Sky Automated Survey for Supernovae (ASAS-SN) Light Curve Server v1.0}",
      journal = {PASP},
         year = 2017,
        month = oct,
       volume = {129},
       number = {980},
        pages = {104502},
          doi = {10.1088/1538-3873/aa80d9},
archivePrefix = {arXiv},
       eprint = {1706.07060},
 primaryClass = {astro-ph.SR},
       adsurl = {https://ui.adsabs.harvard.edu/abs/2017PASP..129j4502K}
}

@ARTICLE{Reegen2011CoAst.163....3R,
       author = {{Reegen}, P.},
        title = "{SigSpec User's Manual}",
      journal = {Communications in Asteroseismology},
         year = 2011,
        month = dec,
       volume = {163},
        pages = {3},
          doi = {10.48550/arXiv.1006.5081},
archivePrefix = {arXiv},
       eprint = {1006.5081},
 primaryClass = {astro-ph.IM},
       adsurl = {https://ui.adsabs.harvard.edu/abs/2011CoAst.163....3R}
}

@INPROCEEDINGS{Labadie-Bartz2020svos.conf..137L,
       author = {{Labadie-Bartz}, J. and {Carciofi}, A.~C.},
        title = "{Be star variability as seen from ground-based and space photometry}",
    booktitle = {Stars and their Variability Observed from Space},
         year = 2020,
       editor = {{Neiner}, C. and {Weiss}, W.~W. and {Baade}, D. and {Griffin}, R.~E. and {Lovekin}, C.~C. and {Moffat}, A.~F.~J.},
        month = jan,
        pages = {137-145},
       adsurl = {https://ui.adsabs.harvard.edu/abs/2020svos.conf..137L}
}

@ARTICLE{Rivinius2001A&A...369.1058R,
       author = {{Rivinius}, Th. and {Baade}, D. and {{\v{S}}tefl}, S. and {Townsend}, R.~H.~D. and {Stahl}, O. and {Wolf}, B. and {Kaufer}, A.},
        title = "{Stellar and circumstellar activity of the Be star mu Centauri. III. Multiline nonradial pulsation modeling}",
      journal = {A\&A},
         year = 2001,
        month = apr,
       volume = {369},
        pages = {1058-1077},
          doi = {10.1051/0004-6361:20010185},
       adsurl = {https://ui.adsabs.harvard.edu/abs/2001A&A...369.1058R}
}

@ARTICLE{Zorec2016A&A...595A.132Z,
       author = {{Zorec}, J. and {Fr{\'e}mat}, Y. and {Domiciano de Souza}, A. and {Royer}, F. and {Cidale}, L. and {Hubert}, A.-M. and {Semaan}, T. and {Martayan}, C. and {Cochetti}, Y.~R. and {Arias}, M.~L. and {Aidelman}, Y. and {Stee}, P.},
        title = "{Critical study of the distribution of rotational velocities of Be stars. I. Deconvolution methods, effects due to gravity darkening, macroturbulence, and binarity}",
      journal = {A\&A},
         year = 2016,
        month = nov,
       volume = {595},
          eid = {A132},
        pages = {A132},
          doi = {10.1051/0004-6361/201628760},
       adsurl = {https://ui.adsabs.harvard.edu/abs/2016A&A...595A.132Z}
}

@ARTICLE{Hanes2019AJ....157..129H,
       author = {{Hanes}, Richard J. and {Waskie}, Steven and {Labadie-Bartz}, Jonathan M. and {Wall}, Audrey and {Boyer}, Amber and {McSwain}, M. Virginia},
        title = "{Stellar Parameters for Pulsating B-star Candidates in the Kepler  Field}",
      journal = {AJ},
         year = 2019,
        month = mar,
       volume = {157},
       number = {3},
          eid = {129},
        pages = {129},
          doi = {10.3847/1538-3881/ab064e},
archivePrefix = {arXiv},
       eprint = {1902.09585},
 primaryClass = {astro-ph.SR},
       adsurl = {https://ui.adsabs.harvard.edu/abs/2019AJ....157..129H}
}

\end{document}